\documentclass[a4paper,conference]{IEEEtran}

\ifCLASSINFOpdf
\else
\fi
\ifCLASSOPTIONcompsoc
 \usepackage[caption=false,font=normalsize,labelfont=sf,textfont=sf]{subfig}
\else
 \usepackage[caption=false,font=footnotesize]{subfig}
\fi
\usepackage{url}

\usepackage[english]{babel}

\usepackage{xcolor}

\usepackage{soul}

\usepackage[textsize=tiny,colorinlistoftodos]{todonotes}

\usepackage[range-phrase={\,--\,}, range-units=single, per-mode=symbol, detect-all]{siunitx}

\makeatletter
  \@addtoreset{paragraph}{section}
\makeatother

\usepackage[
        bibstyle=ieee,
        citestyle=numeric-comp,
        maxcitenames=6,
        doi=false,
        eprint=false
    ]{biblatex}
\AtBeginBibliography{\footnotesize}

\AtEveryBibitem{
  \clearfield{urlyear}%
  \clearlist{language}%
}

\newcommand{\preprintnote}[1]{%
 \begin{refsection}%
   This is a preprint of a work accepted but not yet published at the \citefield{#1}{booktitle}. Please cite as: \fullcite{#1}.%
 \end{refsection}%
}

\usepackage{fancyhdr}

\fancypagestyle{preprintpage}{
    \fancyhf{}
    \fancyfoot[C]{\footnotesize \preprintnote{friese2024ml}}

}

\usepackage[acronym]{glossaries}
\newacronym{vr}{VR}{Virtual Reality}
\newacronym{xr}{XR}{eXtended Reality}
\newacronym{qoe}{QoE}{Quality of Experience}
\newacronym{qos}{QoS}{quality of service}
\newacronym{uav}{UAV}{unmanned aerial vehicle}
\newacronym{faas}{FaaS}{Function-as-a-Service}
\newacronym{pubsub}{Pub/Sub}{Publish/Subscribe}
\newacronym{h3d}{H3D}{holographic 3D}
\newacronym{ai}{AI}{artificial intelligence}
\newacronym{nbmp}{NBMP}{network-based media processing}
\newacronym{kpi}{KPI}{key performance indicator}
\newacronym{hc}{\emph{HoloCom}}{\emph{Holographic Communication}}
\newacronym{ml}{ML}{machine learning}
\newacronym{rem}{REM}{radio environment map}
\newacronym{drl}{DRL}{deep reinforcement learning}
\newacronym{sdr}{SDR}{software-defined radio}
\newacronym[firstplural=radio access technologies]{rat}{RAT}{radio access technology}
\newacronym{ran}{RAN}{radio access network}
\newacronym{tcas}{TCAS}{traffic alert and collision avoidance system}
\newacronym{ga}{GA}{general aviation}
\newacronym{mcs}{MCS}{Modulation and Coding Scheme}
\newacronym{fec}{FEC}{forward error correction}
\newacronym{api}{API}{application programming interface}
\newacronym{lstm}{LSTM}{long short term memory}
\newacronym{cnn}{CNN}{Convolutional Neural Network}
\newacronym{cam}{CAM}{Class Activation Map}

\usepackage{balance}
\usepackage{cleveref}
\usepackage[all]{nowidow}
\usepackage{url}

\begin{document}
%

\title{ML-Supported Graphical Continuous Monitoring System for Split Cloud Computing Infrastructure}



%
\author{
    \IEEEauthorblockN{
        Ingo Friese\IEEEauthorrefmark{4},
        Thomas Markert\IEEEauthorrefmark{4},
        Mandy Galkow-Schneider\IEEEauthorrefmark{4},\\
        Sergiy Melnyk\IEEEauthorrefmark{1},
        Qiuheng Zhou\IEEEauthorrefmark{1},
        Hans D. Schotten\IEEEauthorrefmark{1}\IEEEauthorrefmark{2}
    }
    \IEEEauthorblockA{
        \IEEEauthorrefmark{1}
        Intelligent Networks,
        German Research Center for Artificial Intelligence (DFKI), Kaiserslautern, Germany \\
        Email: \{sergiy.melnyk, qiuheng.zhou, hans\_dieter.schotten\}@dfki.de
    }
    \IEEEauthorblockA{
        \IEEEauthorrefmark{2}
        Institute for Wireless Communication and Navigation,
        University of Kaiserslautern (RPTU), Kaiserslautern, Germany\\
        Email: schotten@rptu.de
    }
    \IEEEauthorblockA{
        \IEEEauthorrefmark{4}
        Deutsche Telekom AG, Berlin, Germany \\
        Email: \{ingo.friese, thomas.markert, mandy.galkow-schneider\}@telekom.de
    }
    
}

\maketitle

\thispagestyle{preprintpage}


\begin{abstract}
  6G network architectures will be characterized by new services and features such as split computing. This requires precise knowledge about the status of potential cloud environments. In this paper, we introduce a \gls{ml}-supported continuous monitoring service that is essential for the operation of complex infrastructures. The service collects metrics on a regular basis and forms graphical representations that can be assessed by both humans and a \gls{ml}-supported service. This increases the traceability of \gls{ai}-based decisions.The paper covers features of the graphical representation, challenges of metric data collection as well as details of the \gls{ml} service and its model. Capabilities like historic data or activation maps are briefly introduced.
  
\end{abstract}


\section{Introduction}
The 6th generation of mobile networks is facing a wide range of new requirements and expectations, leading to a complex, primarily software-based, and cloud-native architecture. The research project \emph{6G NeXt} \cite{6gnext} aims to develop a service that continuously monitors various system components, such as radio equipment, mobile core, cloud infrastructures, and communication services. Cloud systems, in particular, are the focus of the monitoring because \emph{6G NeXt} implements a dynamic distribution of computing tasks to different available cloud resources in real-time, also known as split computing. A prerequisite for this technology is the availability of data regarding the status, current system load, system latency, outages, or malfunctions of each cloud system. The programming of an algorithm is challenging, as many system parameters are interdependent. Therefore, we have opted for a machine learning approach. We have developed a monitoring service that collects various technical parameters of different cloud systems and feeds them into a neural network, enabling decisions about the resource to use and the detection of outages and overloads. Since neural networks are not interpretable~\cite{mytos_article}, we have neatly involved humans in the fault-detection process. The monitoring service uses an \gls{ai}- and human-readable graphic representation and a tool-set that supports administrators or DevOps to detect the root cause of problems very quickly.

\section{Graphical Representation Engine}

\begin{figure}
    \centering
    \includegraphics[width=.53\linewidth]{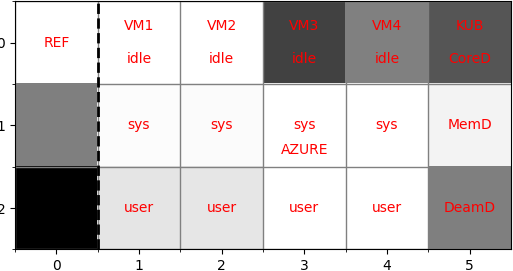}
    \caption{System Status Plot}
    \label{fig:overview}
\end{figure}

While an \gls{ml}-based service is capable of processing tabular data, humans are better at working with graphical representations of data \cite{graph_perception}. \Cref{fig:overview} illustrates an exemplary status of a Kubernetes Cluster running in a cloud. In our approach, each data point is represented by a square colored light or dark in relation to its value. Generally, light squares represent small values (e.\,g., for system usage), while dark squares indicate high values associated with heavy load and the potential source of problems. Column 0 serves as a visual reference for 0, 50, and 100 percent of color. Columns 1, 2, 3, and 4 represent virtual CPUs, displaying system and user load as well as idle time. Column 5 shows deltas in the number of currently used cores, memory usage, and daemons of the cluster. Particularly, the dark color here indicates that the cluster started additional virtual CPU cores to handle the load. This is a clear sign of a stress situation in this example.

The application of tabular data transformation to images is already applied for intrusion detection \cite{novikova}. In our methodology, each data point represents precisely one square of pixels. Several data points can be grouped in a matrix of any reasonable size. This way, even 10K (100x100) data points fit easily on a standard screen. The resulting plot might be composed of different subgroups, such as a specific cloud, a dedicated CPU/GPU, network and radio interfaces, and other subsystems. Additional labels and separators enhance the readability.

\section{Metrics Layer}
In our architecture, local monitoring services \cite{telegraf} send their data to one or more time series databases \cite{influx} every 10 seconds. Synchronization issues may arise in a distributed system due to unpredictable latency in transmission, and metric server plugins cannot ensure the simultaneous measurement of all their data. However, monitoring the performance and health of our infrastructure does not necessitate very strict timing. For the monitoring service, we acknowledge that data contained in a plot marked with a dedicated timestamp might be measured slightly earlier or later around the timestamp.

In addition to typical technical data, non-technical data may also be integrated. For instance, combining weather data with radio channel data could provide a clue about a decreasing signal-to-noise ratio. Furthermore, it is crucial to incorporate volatile data points that show significant changes in case of malfunctions.

\balance
\section{Machine Learning}
The core of the monitoring service is a \gls{cnn} and its pre-trained model. The service was trained with images representing normal and various stress situations. The resulting model is employed to automatically detect outages, overloads, and abnormal system situations. The service provides data about available system resources to the split computing system. Moreover, once the service identifies an unusual situation, a visual representation of system data is presented to the administrator. The neural network is built with the TensorFlow Keras API \cite{keras}. We experimented with flattened input tensors and a fully dense layer model, as well as a 2-dimensional tensor using a convolutional model. It was observed that the positions of the colored squares are crucial, and training and prediction results are significantly improved using a \gls{cnn}.

Different types of data require distinct methods of graphical representation. This aids the \gls{cnn} in recognizing the intended features:
\subsubsection{Linear}
Data such as CPU usage, memory, hard disk, etc., typically relies on percentage values and can be represented linearly, with zero percent corresponding to white and 100 percent corresponding to black in a linear progression.

\subsubsection{Exponential}
In situations where the emphasis is on highlighting very high values (e.\,g., when detecting overload), an exponential mapping function is employed between the measurement value and the color code. Low and moderate values are depicted in light colors, while exceedingly high values appear very dark.

\subsubsection{Logarithmic}
Mapping 255 grey levels to a wide range of values, such as 1 up to 50 million bits per second network traffic, necessitates a logarithmic mapping function. Otherwise, both humans and a \gls{cnn} may struggle to discern the difference between an outage and minimal traffic on the network interface.

\begin{figure}
    \centering
    \subfloat[]{%
        \includegraphics[width=.47\linewidth]{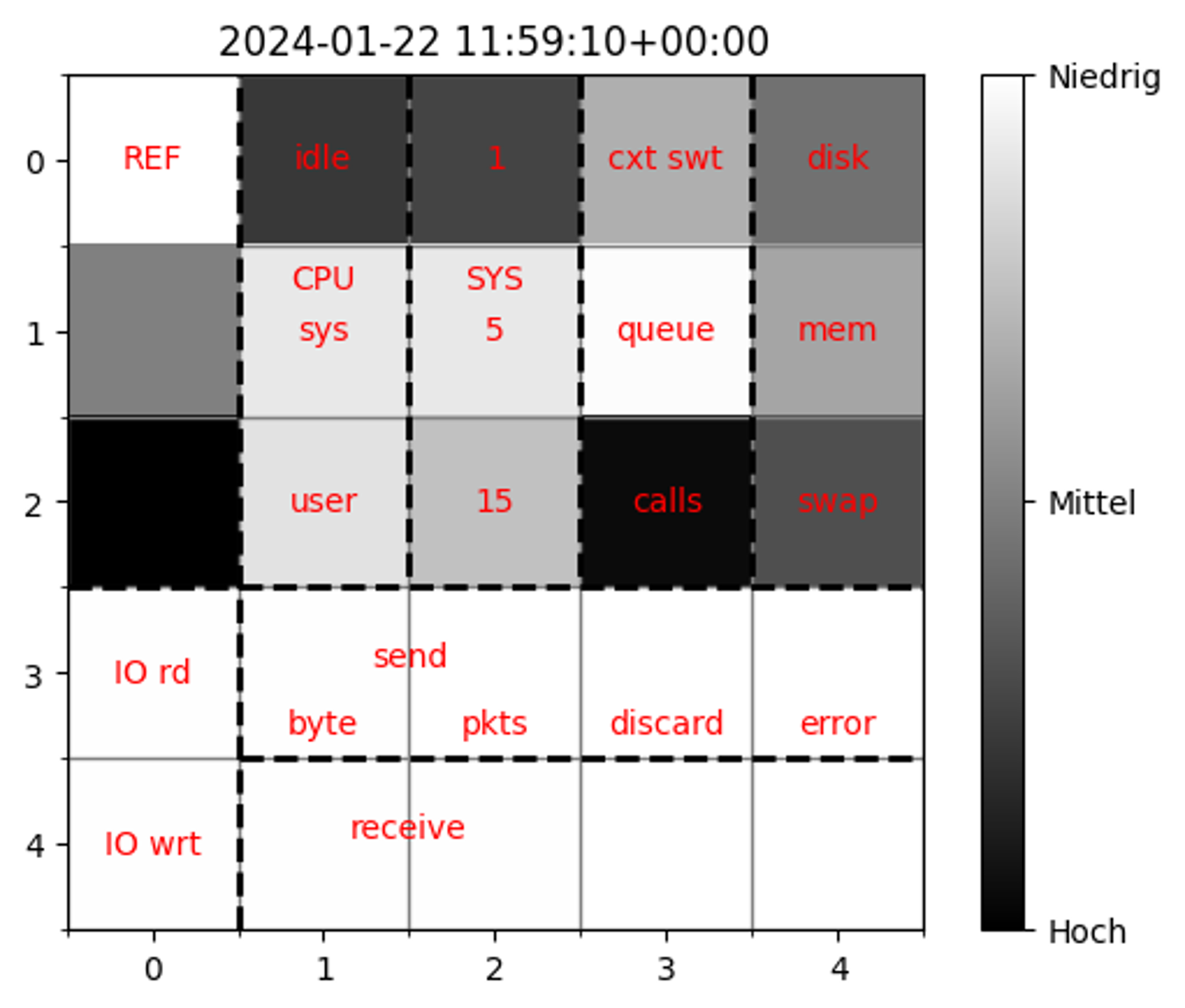}\textbf{}
        \label{fig:stress_orig}
        }%
    \subfloat[]{%
        \includegraphics[width=.47\linewidth]{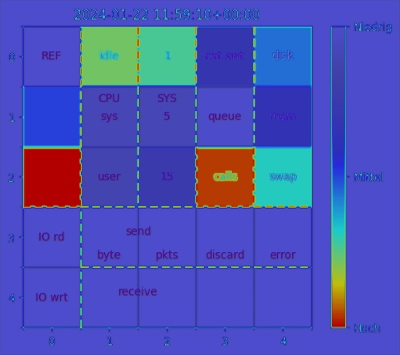}
        \label{fig:stress_cam}
        }%
    \caption{From original view \protect\subref{fig:stress_orig}, the monitoring service  detected a stress situation and provides the \protect\subref{fig:stress_cam} Grad-\gls{cam} view.}
    \label{fig:cam}
\end{figure}

\emph{Service Support Functions}:
The monitoring service allows a user to access historical system data. Data preceding the critical situation can be retrieved from the database. This enables the observation of developments, and it becomes possible to determine the time at which an issue started. For a critical plot, such as \cref{fig:stress_orig}, a user can view the Gradient \gls{cam} \cite{cam_article}. This technology identifies the most influential neurons for a decision in a \gls{cnn} and maps its results as an overlay to the relevant image, as shown in \cref{fig:stress_cam}. This aids the administrator in understanding why the machine learning model decided to trigger an alarm.

\section{Conclusion}
\label{sec:conclusion}
The \gls{ml}-supported graphical monitoring service is an indispensable tool for managing complex system architectures. It can be applied in future network infrastructures, such as 6G, as well as in various industries. The inclusion of a human administrator addresses the issue of the in-transparency of AI decisions. Future work will concentrate on operational aspects such as independent learning of different features, federated learning, or data augmentation in the case of rare failure data.

\section*{Acknowledgements}


Funded by the Bundesministerium für Bildung und Forschung (BMBF, German Federal Ministry of Education and Research) -- 16KISK174K, 16KISK177.

We would like to note that there exists a EU patent application with the reference number 24 160 559.1 related to the presented work.

\printbibliography



\end{document}